\documentclass{aa}

\usepackage{graphicx}
\usepackage{txfonts}

\begin{document}

   \title{Rest-UV absorption along the D$_n$4000 sequence: MgII as a statistical tracer of evolved stellar populations}

   \subtitle{}

   \author{Cheng Cheng\inst{1,2,3}\corrauth{chengcheng@nao.cas.cn}
        \and Jia-sheng Huang\inst{1,2}\email{jhuang@nao.cas.cn}
        \and Wei-Jian Guo\inst{4,5}\email{guowj@bao.ac.cn}
        \and Weichen Wang\inst{1,2}
        }

   \institute{Chinese Academy of Sciences South America Center for Astronomy (CASSACA), National Astronomical Observatories, CAS (NAOC), Beijing 100101, People's Republic of China
   \email{chengcheng@nao.cas.cn}
   \and
   Centro Conjunto China-Chile de Astronom\'ia (CCJCA), Departamento de Astronom\'ia, Universidad de Chile, Camino el Observatorio 1515, Las Condes, Santiago, Chile
   \and
   CAS Key Laboratory of Optical Astronomy, National Astronomical Observatories, Chinese Academy of Sciences, Beijing 100101, People's Republic of China
   \and
   National Astronomical Observatories, Chinese Academy of Sciences, 20A Datun Road, Chaoyang District, Beijing 100101, China
   \and
   Centre for Extragalactic Astronomy, Department of Physics, Durham University, South Road, Durham, DH1 3LE, UK
   }

  \abstract
    {As the 4000\,\AA\ break becomes observationally inaccessible for typical optical or near-infrared spectroscopy beyond $z\sim1.5$, identifying reliable rest-UV features is essential for characterizing evolved stellar populations at high redshifts.}
    {We aim to establish the rest-frame MgII $\lambda\lambda2796,2803$ absorption doublet as a statistical tracer of evolved stellar populations by calibrating it against standard optical diagnostics.}
    {Using galaxy spectroscopy from the Dark Energy Spectroscopic Instrument (DESI) Data Release 1 at $0.4<z<0.8$, we stack galaxies in bins of the optical D$_n$4000 index. We then measure the mean equivalent widths (EWs) of MgII, MgI, and H$\delta$ along the stellar-population sequence.}
    {We find that the EWs of MgII and MgI increase monotonically with D$_n$4000, while H$\delta$ varies only mildly along the sequence and lies below the single-burst model predictions. The observed trends are broadly consistent with theoretical stellar population models.}
    {Strong rest-UV MgII absorption is therefore a practical population-level indicator of evolved galaxies, although it does not give a precise age for an individual object. The calibration offers a reference for narrow- and medium-band searches for strong MgII absorbers at high redshift.}

\titlerunning{MgII 2800 as a stellar age indicator}
\authorrunning{Cheng et al.}

\maketitle
\nolinenumbers

\section{Introduction}

\label{sec:intro}
Massive quiescent galaxies preserve a fossil record of early star formation, chemical enrichment, and the buildup of the red sequence, and therefore provide key constraints on galaxy quenching and stellar mass assembly across cosmic time \citep[e.g.,][]{thomas2005, bezanson2013, peng2015, carnall2019}.
Identifying such systems at intermediate and high redshift, however, remains observationally challenging.
Common photometric selections, such as $BzK$ and $UVJ$, rely on well-measured multi-band spectral energy distributions that extend into the near-infrared \citep{daddi2004, labbe2005, williams2009, whitaker2011, 2013ApJ...777...18M}.
Spectroscopic confirmation, by contrast, usually depends on rest-frame optical diagnostics such as D$_n$4000, Balmer absorption, and metal-line indices \citep{balogh1999, kauffmann2003, thomas2003}.
In practice, both approaches are expensive for large samples: sufficiently deep near-infrared imaging is not always available over wide areas, while continuum spectroscopy of adequate quality to measure rest-frame optical indices is generally restricted to relatively bright galaxies.
As a result, large and uniformly characterized samples of quiescent galaxies at intermediate and high redshift remain comparatively limited, especially when robust stellar-population information is required \citep[e.g.,][]{kriek2006, onodera2012, belli2015, estradacarpenter2020}.

A further limitation is that the most widely used diagnostics for quiescent galaxies are anchored primarily in the rest-frame optical to near-infrared.
Beyond $z\sim1.5$, these features shift into observed near-infrared wavelengths, where obtaining large spectroscopic samples becomes substantially more demanding \citep[e.g.,][]{kriek2008}.
By contrast, the rest-frame UV remains accessible over a broad redshift range in the observed optical or near-infrared, and could help identify evolved stellar populations \citep{2004MNRAS.350.1322F, 2005ApJ...626..680D, 2012AJ....144...47F, 2013ApJ...762...46P}. However, quiescent galaxies are intrinsically faint in the UV, and until recently the available galaxy samples lacked either the redshift leverage or the spectral depth needed to establish systematically how UV absorption features vary with stellar population state \citep[e.g.,][]{fanelli1990, leitherer2011, 2026arXiv260405022J}. As a result, the rest-UV remains much less empirically calibrated than the familiar optical framework for identifying and characterizing quiescent galaxies.

On the other hand, the rest-frame UV contains a rich set of stellar and interstellar features, including MgII $\lambda\lambda2796,2803$ (hereafter MgII), MgI $\lambda2852$ (hereafter MgI), Fe absorptions, and continuum breaks near 2640 and 2900\,\AA from old stellar populations \citep{1996Natur.381..581D, 1997ApJ...484..581S, 2001MNRAS.323..385N, 2002A&A...381L..68C, 2004AJ....127.2455A, 2004Natur.430..184C, 2004ApJ...614L...9M}. These features have long been used for redshift measurement, stellar population measurements, outflow studies, and interstellar-medium diagnostics \citep[e.g.,][]{2005ApJ...626..680D, weiner2009,martin2012,du2016}, but their systematic behavior along the optical stellar-population sequence has not been established with comparably large samples, partly due to the scarcity of high-S/N rest-frame optical spectra for red galaxies at $z>0.5$. This is particularly relevant for evolved galaxies, whose UV continua are faint but still retain measurable metal-line absorption from F-, G-, and K-type stars \citep{1985ApJS...57..711F, 1999mdrg.conf...71D, 2003MNRAS.341..464N}. On large samples, \citet{lecras2016} stacked SDSS-III/BOSS galaxies at $z\sim0.6$ and found that MgI, FeI, and BL3096 trace the UV-upturn, the old UV-bright population long known in local early-type galaxies \citep{burstein1988, maraston2000}.

MgII is therefore a promising empirical tracer of evolved stellar populations. Although the doublet is also commonly seen as a resonance feature associated with interstellar absorption and galactic-scale outflows in star-forming galaxies and quasars \citep[e.g.,][]{1992ApJS...80....1S, 2018A&A...617A..62F, 2025AJ....170...16N}, its integrated strength in quiescent systems is expected to be shaped primarily by the stellar continuum and photospheric absorption. In young, star-forming galaxies or quasars, the bright rest-UV continuum from massive stars tends to weaken the apparent MgII equivalent width, whereas in evolved galaxies the UV continuum is intrinsically fainter and the absorption feature can emerge with higher contrast \citep[typical EW $<2$\AA,][]{2014MNRAS.441..886F}. Strong MgII absorption may therefore mark massive, old stellar populations at high redshift, motivating narrow-band searches for redshifted MgII (for example, MgII at $z\sim2.29$ falls within the NB921 band).

As a first step toward selecting absorption-line targets with deep narrow-band imaging, we begin by establishing the relation between MgII EW and stellar-population properties.
Stacking large samples along the $D_n4000$ sequence recovers the average MgII behavior as a function of stellar-population state. DESI DR1 \citep{DESI2024} is well suited for this: unlike SDSS-III/BOSS \citep{dawson2013}, whose galaxy sample reaches $z\sim0.7$ at $i<19.9$, the DESI LRG sample \citep{zhou2023} reaches $z_\mathrm{fiber}<21.6$ and extends to $z\sim1.1$, probing a more representative, lower-mass red-galaxy population. At $0.4<z<0.8$, both $D_n4000$ and MgII are covered in the same spectra, allowing us to connect the rest-UV appearance of galaxies to their optical stellar-population state. In this paper, we stack DESI spectra in bins of $D_n4000$ and measure the evolution of MgII equivalent width across the sequence, to place MgII in a broader empirical framework for evolved galaxies. Our aim is to establish an observational reference for interpreting rest-UV absorption features in evolved galaxies at higher redshift, where rest-optical diagnostics are difficult to obtain.

\begin{figure}
\centering
\includegraphics[width=\columnwidth]{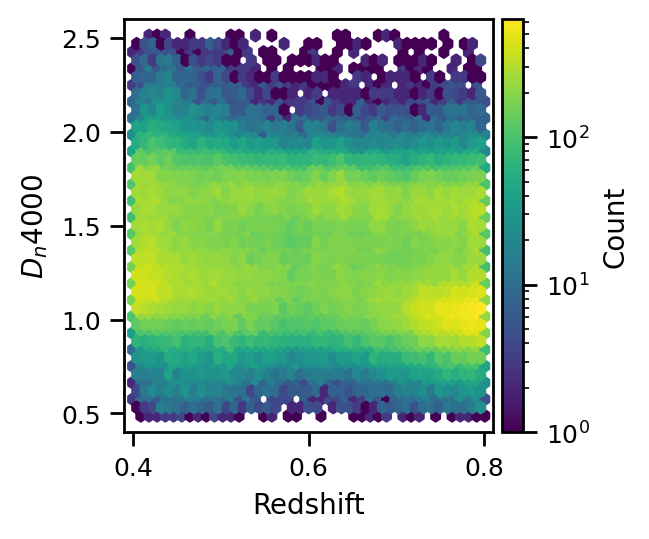}
\caption{
Distribution of the DESI galaxies used for stacking in redshift and D$_n$4000 for $0.4<z<0.8$.
The stacks are built in five D$_n$4000 bins spanning $0.5\le D_n4000<2.5$, in two redshift intervals ($0.4<z<0.6$ and $0.6<z<0.8$).
}
\label{fig:sample}
\end{figure}

\begin{figure*}
\centering
\includegraphics[width=\textwidth]{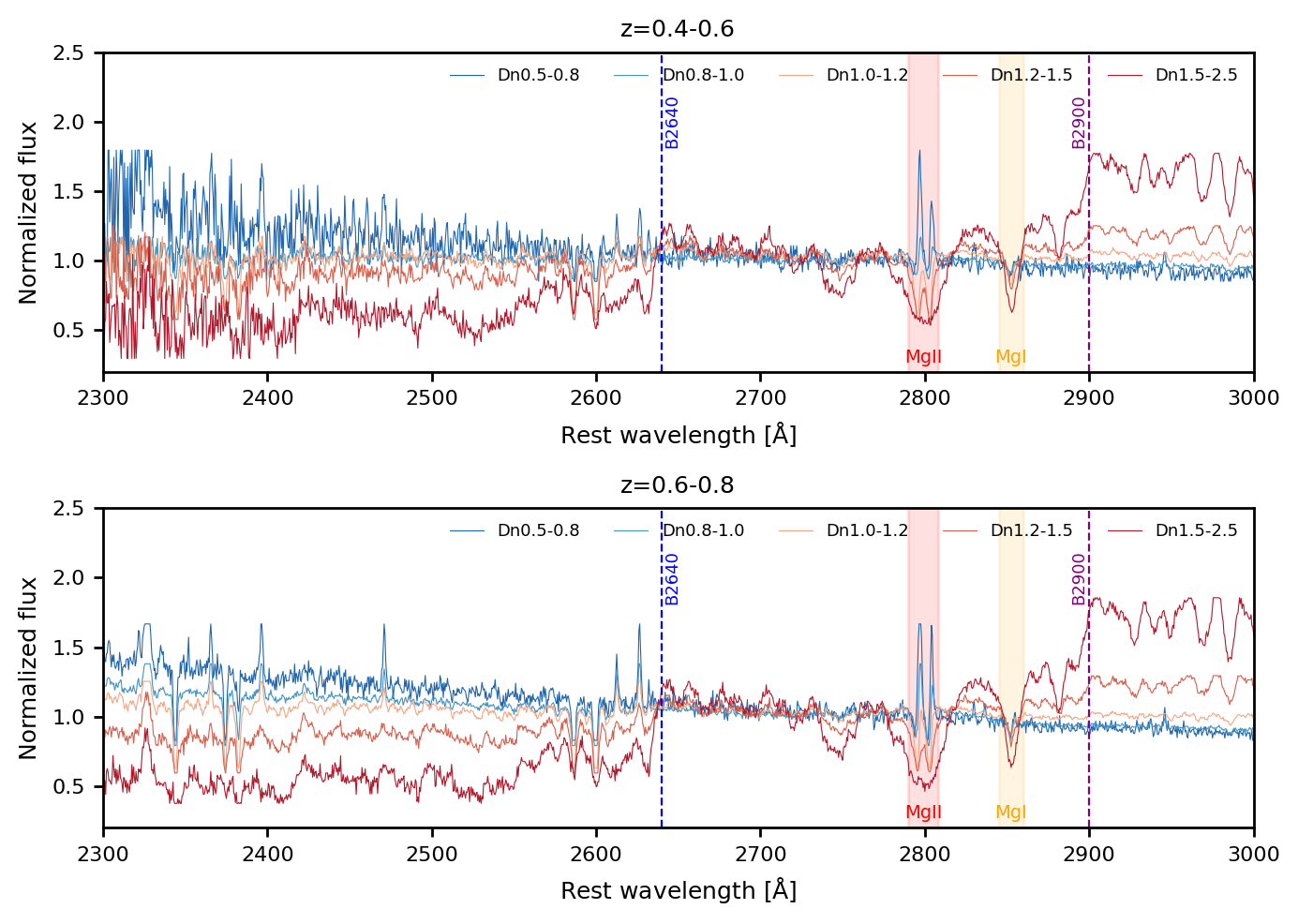}
\caption{Full rest-UV stacked spectra (2300--3000\,\AA) for the $z=0.4$--$0.6$ (top) and $z=0.6$--$0.8$ (bottom) samples.
The MgII and MgI lines and the B(2640) and B(2900) continuum breaks are marked.}
\label{fig:fulluv}
\end{figure*}

\begin{figure*}
\centering
\includegraphics[width=\textwidth]{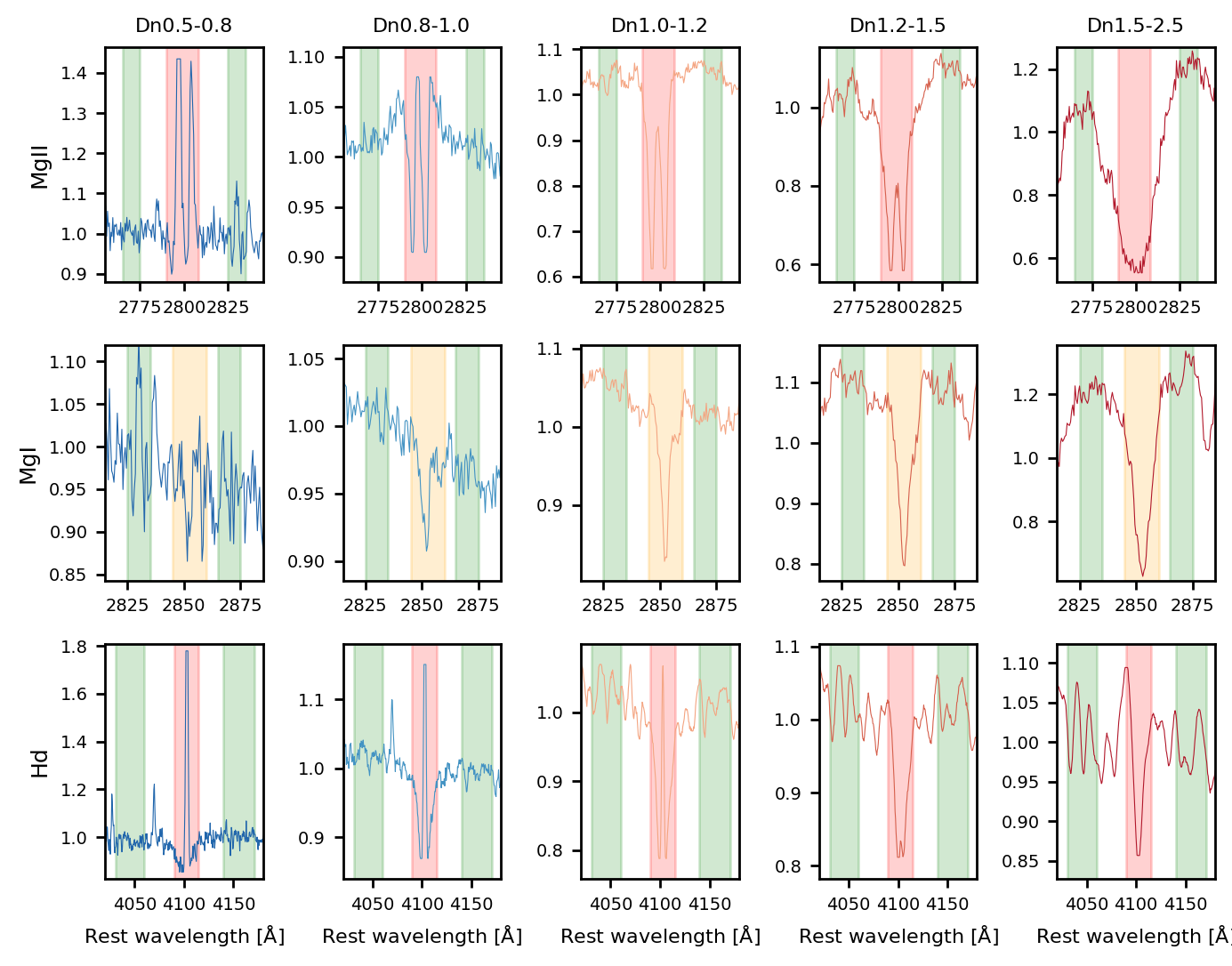}
\caption{
Median-stacked DESI spectra for the $0.4<z<0.6$ sample in five D$_n$4000 bins.
Top panel: the MgII region around 2800\,\AA, where the absorption trough deepens progressively from low to high D$_n$4000.
Middle panel: the MgI $\lambda2852$ region, where the absorption also deepens toward high D$_n$4000.
Bottom panel: the H$\delta$ region, where the absorption is strongest at intermediate D$_n$4000 and weaker in both the youngest and oldest stacks.
These stacks show directly that the rest-UV and rest-optical spectral appearance evolves coherently along the D$_n$4000 sequence.
}
\label{fig:stack}
\end{figure*}

\section{Data and methods}
\label{sec:data}

\subsection{DESI galaxy sample}
We select DESI DR1 sources with $0.4<z<0.8$, \texttt{SPECTYPE}=\texttt{GALAXY}, and \texttt{ZWARN}=0, yielding approximately $2\times10^5$ spectra. The ZWARN = 0 criterion ensures robust redshift determinations, which are typically anchored by high-quality optical features. The rest-UV continuum of individual evolved galaxies is often very faint, giving low signal-to-noise ratios (S/N) at $\sim 2800$\,\AA, so we deliberately avoid imposing an explicit UV S/N threshold. Such a cut would systematically bias our sample by preferentially excluding the reddest, most massive quiescent systems that are of primary interest.

This redshift interval is chosen so that both the narrow 4000-\AA\ break and the MgII $\lambda\lambda2796,2803$ region fall within the DESI spectral coverage. Our goal is to examine how rest-UV absorption changes along the observed D$_n$4000 sequence, so we do not preselect quiescent or weak-emission systems. Instead, we retain the full galaxy population and use D$_n$4000 itself to organize the stacks. 

\subsection{Sample distribution and stacking in D$_n$4000 bins}

We shift each spectrum to the rest frame according to $\lambda_\mathrm{rest} = \lambda_\mathrm{obs}/(1+z)$, and the flux density is transformed as $F_\mathrm{rest} = F_\mathrm{obs}(1+z)$, using only pixels with \texttt{MASK}=0.
We place all spectra on a common rest-frame wavelength grid of 0.5\,\AA.

We measure D$_n$4000 using the narrow definition of \citet{balogh1999},
with the blue continuum window at 3850--3950\,\AA\ and the red continuum window at 4000--4100\,\AA.
D$_n$4000 is used here as the organizing axis for the stacks, since it provides a compact optical summary of stellar population state and is less sensitive to absolute flux calibration than broad-band color measures. Figure~\ref{fig:sample} shows the distribution of the selected galaxies in redshift and D$_n$4000.

We divide the sample into five D$_n$4000 bins:
[0.5,0.8), [0.8,1.0), [1.0,1.2), [1.2,1.5), and [1.5,2.5).
To test for redshift-dependent effects, we perform the stacking separately in two redshift intervals, $0.4<z<0.6$ and $0.6<z<0.8$.

Within each $D_n4000$ bin, we construct median stacks at each rest-frame wavelength to improve the signal-to-noise ratio and suppress residual artifacts and low-S/N outliers. The stacks represent the average UV spectra of galaxies with similar stellar populations (Figure~\ref{fig:fulluv}), enabling measurements of the absorption and break features.

\begin{table*}[ht!]
\caption{Equivalent-width measurement windows.}
\label{tab:ew_windows}
\centering
\begin{tabular}{c c c c}
\hline\hline
Feature & Line window (\AA) & Blue continuum (\AA) & Red continuum (\AA) \\
\hline
MgII                & 2784--2814 & 2762--2782 & 2818--2838 \\
$\mathrm{Mg\,\textsc{i}}~\lambda2852$     & 2839--2865 & 2818--2838 & 2906--2936 \\
H$\delta$ & 4090--4115 & 4031--4060 & 4140--4171 \\
\hline
\end{tabular}
\tablefoot{The MgII and MgI windows follow the mid-UV index definitions of \citet{fanelli1992}.}
\end{table*}

\begin{figure*}
\centering
\includegraphics[width=0.48\textwidth]{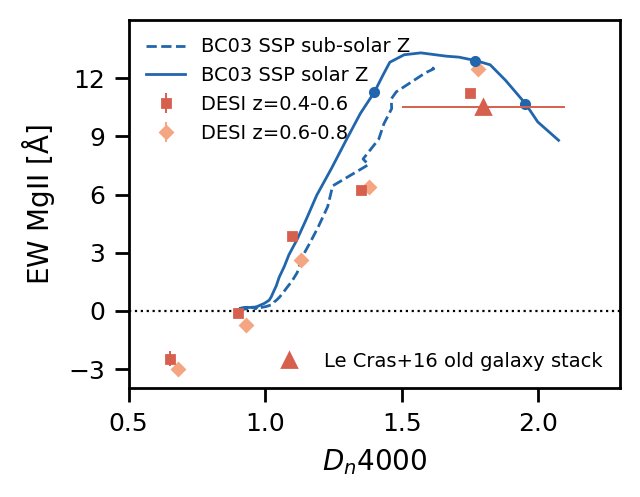}\hfill
\includegraphics[width=0.48\textwidth]{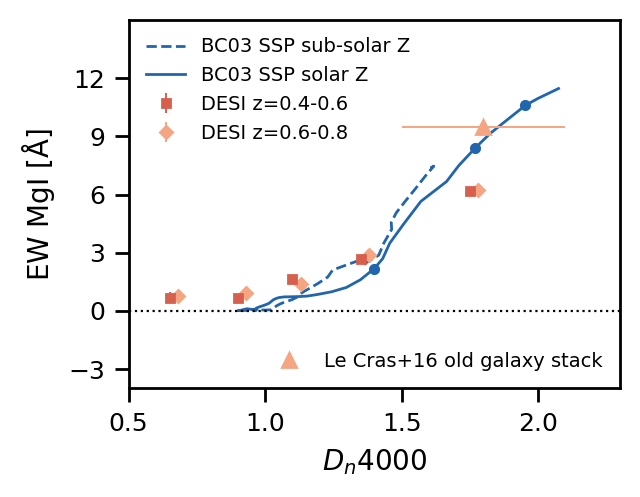}
\caption{
Left panel: MgII $\lambda\lambda2796,2803$ EW as a function of D$_n$4000 for DESI stacked spectra. Squares and diamonds show the two redshift intervals ($0.4<z<0.6$ and $0.6<z<0.8$). Also shown are BC03 SSP tracks for solar ($Z=0.02$) and sub-solar ($Z=0.004$) (solid and dashed curves); dots along the tracks mark ages of 1, 5, and 10~Gyr. The dark red triangle marks the old-galaxy stack of \citet{lecras2016} at $z\sim0.6$, with the horizontal bar showing the approximate D$_n$4000 range.
Right panel: MgI $\lambda2852$ EW as a function of D$_n$4000, compared with BC03 SSP models. The dark orange triangle marks the old-galaxy stack of \citet{lecras2016}.
Both EWs strengthen monotonically toward larger D$_n$4000, consistent with increasingly evolved stellar populations. The sub-solar SSP track saturates at D$_n$4000$\approx1.6$, because the 4000\,\AA\ break is weaker at low metallicity.
}
\label{fig:mgii}
\end{figure*}

\subsection{Equivalent-width measurements and uncertainty estimation}

Figure~\ref{fig:stack} presents a zoom-in view of the stacked spectra, showing that the UV absorption features become progressively more prominent toward higher $D_n4000$. To quantify this trend, we measure the equivalent widths (EWs) of MgII, MgI, and H$\delta$ from the stacked spectra. We adopt a local pseudo-continuum approach for the EW measurements, given the crowded nature of the near-UV spectral region. The line and continuum windows for each feature are listed in Table~\ref{tab:ew_windows}. For MgII and MgI we adopt the mid-UV index definitions of \citet{fanelli1992}, which are directly comparable to previous BOSS measurements \citep{lecras2016}.

To estimate the uncertainty on each stacked EW, we use a split-half resampling approach within each $D_n4000$ bin.
For each bin, we randomly divide the galaxies into two halves, construct independent median stacks, and remeasure the EWs.
Repeating this procedure 100 times with different random splits, we adopt the standard deviation of the resulting distribution, multiplied by $\sqrt{2}$ to account for the halved sample size, as the 1$\sigma$ uncertainty.

To interpret the observed trends, we apply the same D$_n$4000 and EW measurements to BC03 \citep{bc03} SSP spectra from the FAST \citep{2009ApJ...700..221K} library (\texttt{ised\_exp.hr}), adopting a Chabrier IMF \citep{chabrier2003}, instantaneous burst ($\tau=10^{6.5}$~yr), at solar ($Z=0.02$) and sub-solar ($Z=0.004$) metallicities. The 43 age steps span $10^{6.5}$ to $10^{10.2}$~yr. Because these instantaneous-burst models contain only stellar absorption, they do not reproduce the MgII emission seen in the lowest-D$_n$4000 stacks, which is interstellar in origin; we therefore retain the measured emission values at low D$_n$4000 (to show that MgII is in emission there) but restrict the model comparison to the absorption-dominated regime.

\section{Results}
\label{sec:results}

Figure~\ref{fig:mgii} shows that the stacked MgII EW increases steadily with $D_n4000$, from emission or weak-absorption values at low $D_n4000$ to EW $\sim 11$--$12.5$\,\AA\ at the highest $D_n4000$ bins. This trend is seen consistently in both redshift intervals, and the BC03 SSP models reproduce the same overall behavior, with solar metallicity giving higher EWs at fixed $D_n4000$ (by $\sim$1--2.5\,\AA\ over $D_n4000\approx1.1$--$1.5$) and the sub-solar track saturating near $D_n4000\approx1.6$.  The MgI measurements show a similar trend in the right panel of Figure~\ref{fig:mgii}, though with smaller EWs than MgII.

\begin{figure*}
\centering
\includegraphics[width=\textwidth]{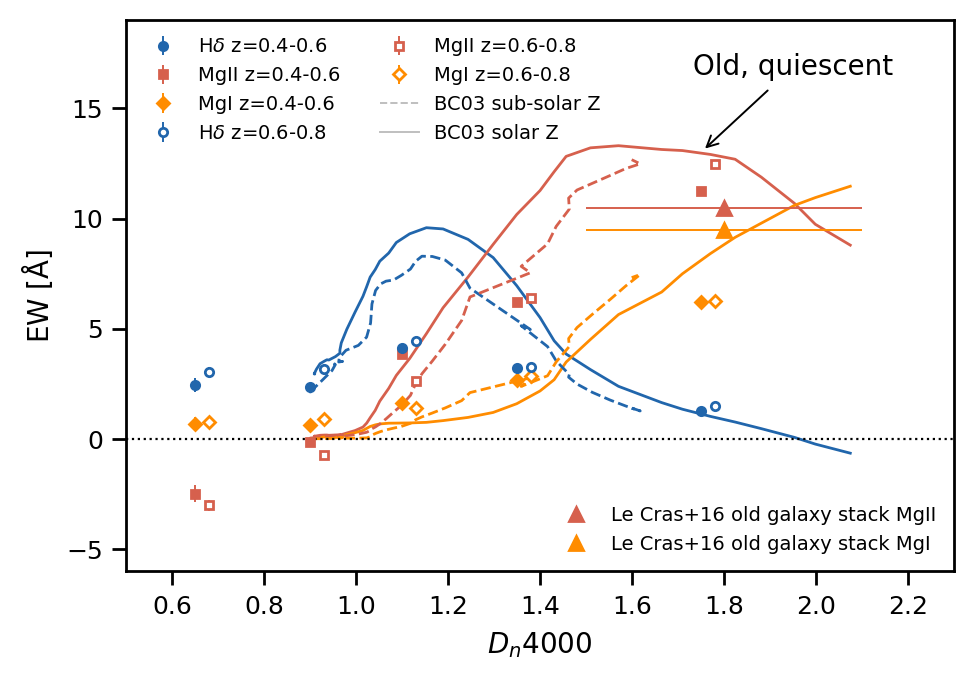}
\caption{Combined DESI measurements of H$\delta$, MgII, and MgI EW as a function of D$_n$4000, for the two redshift intervals (filled: $0.4<z<0.6$; open: $0.6<z<0.8$). Solid and dashed curves show the BC03 SSP predictions for solar and sub-solar metallicity, respectively, in the same colors as the data. MgII and MgI strengthen monotonically toward larger D$_n$4000, whereas H$\delta$ varies only mildly. Triangles mark the MgII (dark red) and MgI (dark orange) values of the old-galaxy stack of \citet{lecras2016}, as in Fig.~\ref{fig:mgii}.}
\label{fig:sequence}
\end{figure*}

In contrast, H$\delta$ varies only slightly along the D$_n$4000 sequence and lies below the SSP model curves (Fig.~\ref{fig:sequence}). MgII and MgI continue to strengthen toward larger $D_n4000$. The same ordering is visible directly in the stacked spectra shown in Figure~\ref{fig:stack}, and the two redshift bins follow the same sequence.

We also compare the two redshift intervals, $0.4<z<0.6$ and $0.6<z<0.8$, for which the DESI $1.5''$ fiber subtends different physical scales ($\sim 8$--$11.5$ kpc). At fixed D$_n$4000, the MgII EWs are consistent, indicating that the observed sequence is not driven by redshift-dependent calibration or aperture effects.

From Figure~\ref{fig:stack}, we can see that the highest-D$_n$4000 stacks show strong broad absorption consistent with an increasingly dominant evolved stellar component, whereas the lowest-D$_n$4000 stacks may contain additional contributions from interstellar absorption or emission infill.
We therefore interpret the EW trend in Figure \ref{fig:sequence} as a statistical rest-UV population sequence. H$\delta$ is strongest in intermediate-age systems, while MgII is the most prominent rest-UV feature in the most evolved stacks.

\section{Discussion}
\label{sec:disc}

\subsection{Stellar population interpretation}

The observed trends of H$\delta$, MgII, and MgI are broadly consistent with a progression in stellar population state along the $D_n4000$ sequence. MgII and MgI strengthen toward larger $D_n4000$, indicating increasingly prominent rest-UV metal absorption in more evolved systems. H$\delta$, by contrast, shows only a mild variation and its stacked EWs lie systematically below the SSP predictions; because we explored only a single family of single-burst models, we caution that H$\delta$ is not well reproduced here and should not be over-interpreted as a post-starburst signature.

 While both features strengthen with $D_n4000$, MgI remains weaker in absolute EW and appears to trace a cooler regime than MgII. Since MgI arises from neutral magnesium, its visibility is naturally favored in lower-temperature photospheres, where Mg is less strongly ionized. The continued rise of MgI toward the highest-$D_n4000$ bins therefore supports the interpretation that progressively cooler stars contribute more strongly along the sequence.

From an observational perspective, however, MgI is less favorable as a practical tracer of old stellar populations. The systems with strong MgI absorption are also those with the faintest rest-UV continua, and the line itself remains weaker than MgII. Although strong MgI may indicate an even more evolved population, MgII is the more practical tracer: it is stronger and easier to measure in the same faint UV continua.

Since MgII is a resonance doublet, some interstellar contribution is expected, particularly in younger galaxies with stronger star formation and outflows. This is most relevant at the low-$D_n4000$ end of the sequence in Figure \ref{fig:sequence}, and \ref{fig:stack}, where interstellar absorption or resonant emission infill may affect the observed line strength. The overall trend, however, shows that these effects do not dominate the stacked relation: the strongest MgII absorption is observed in the highest-$D_n4000$ bins, where the spectra are dominated by evolved stellar populations. We therefore interpret the MgII--$D_n4000$ sequence primarily as a statistical stellar-population trend, while allowing for some non-stellar contribution in the least evolved stacks.

The MgII--$D_n4000$ sequence should not, however, be interpreted as a pure age sequence. The BC03 comparison suggests that metallicity may introduce modest offsets in the predicted relation, although the primary trend is preserved. This implies that the observed trend is driven primarily by stellar aging, with some additional contribution from chemical enrichment along the sequence.
Additional UV diagnostics, such as Fe-sensitive absorption features, would help separate the effects of age, metallicity, and abundance pattern on the rest-UV spectra of evolved galaxies.

One further model caveat concerns the UV continuum itself: the BC03 SSP models do not include the hot low-mass stars that add UV flux in old populations (the UV-upturn; \citep{burstein1988, maraston2000}). As shown by \citet{lecras2016}, MgI is more sensitive to this upturn than MgII; if unmodeled it could be misread as residual star formation, but accounting for it reinforces the passive interpretation of our high-D$_n$4000 stacks. The B(2640) and B(2900) breaks (Appendix, Figs.~\ref{fig:breaks} and \ref{fig:breaks_ew}) provide independent evidence for this evolved UV continuum.

\subsection{Implications for high-redshift red-galaxy searches}

The main application of this work is to provide an empirical rest-UV framework for identifying evolved galaxies at higher redshift. Strong MgII absorption has in fact long been used to identify passive galaxies at high redshift, notably the passively evolving early-type galaxies at $1.4<z<2.5$ in GOODS \citep{2005ApJ...626..680D, maraston2006}, and has motivated dedicated medium-band surveys such as SHARDS \citep{2013ApJ...762...46P}. Our results show that MgII absorption is a practical marker of increasingly evolved stellar populations. This calibration is particularly relevant for surveys targeting red and quiescent galaxies at redshifts where $D_n4000$, Balmer absorption, and optical metal indices become difficult or expensive to obtain spectroscopically. Strong rest-UV MgII absorption therefore offers a way to identify evolved galaxies through narrow-band imaging.

We can assess this possibility using existing HSC broad- and narrow-band data at $z\sim2$, where MgII falls in the NB816 and NB921 bands. For $M_\star\sim10^{11}\,M_\odot$ red galaxies, the continuum around MgII is approximately 25~AB~mag, based on stellar-population models and the observed high-redshift population in COSMOS-Web \citep{2025A&A...704A.339S}. A rest-frame $EW(\mathrm{MgII})=5\,\text{\AA}$ corresponds to an observed equivalent width of $\sim15$--17~\AA\ at $z\sim2$, producing a narrow-band depression of $\sim0.15$~mag. The HSC Deep narrow-band depths are approximately 25-26~AB~mag, comparable to the depth required for a $3\sigma$ measurement of such an absorption feature in a $\sim25$~AB~mag galaxy \citep{2020PASJ...72...86H, 2020PASJ...72..101I}. This suggests that individual massive red galaxies with strong MgII absorption are accessible in the HSC Deep field data. For weaker absorption, e.g. $EW(\mathrm{MgII})\sim3\,\text{\AA}$, the expected signal decreases to only $\sim0.1$~mag, restricting the selection to the brighter end of the population. The observed quiescent stellar mass function at $z\sim2$ implies an integrated number density of a few $\times10^{-5},\mathrm{Mpc}^{-3}$ for galaxies with $M_\star\gtrsim10^{11}\,M_\odot$ \citep[e.g., ][]{2020MNRAS.499.4239S}; combined with the $\sim5\times10^5,\mathrm{Mpc}^3$ volume probed per square degree by the NB816/NB921 redshift slices, this corresponds to roughly 10--20 massive quiescent galaxies per square degree. The area and volume available in the HSC fields at $z\sim2$ therefore make MgII-based selection testable, although the completeness and purity will depend on the intrinsic scatter in galaxy colors and the photometric precision.

At higher redshift, massive quiescent galaxies are rare and their rest-UV continua are faint. At $z=3.205$, the massive quiescent galaxy ZF-UDS-7329 \citep{glazebrook2024} has a rest-UV continuum so faint that MgII is only marginally measured, giving a formal $EW(\mathrm{MgII})\approx14\pm6$\,\AA\ in the \citet{fanelli1992} windows, consistent with the strong-absorption regime of our most-evolved stacks but not a robust detection. At $z\sim 5$, MgII shifts into the JWST/NIRCam F164N band. A massive quiescent galaxy at $z\sim5$ can have a continuum brightness of around F150W $\sim25$~mag, using RUBIES-EGS-QG-1 as an empirical reference. Its spectrum shows a strong 4000~$\text{\AA}$ break ($D_n4000\simeq 1.2$) and evolved stellar absorption features, while our approximate measurement of $EW(\mathrm{MgII})\sim2-3\,\text{\AA}$ is broadly consistent with the weaker-absorption regime suggested by our DESI stacks \citep{2025NatAs...9..280D}. Such objects may therefore be detectable with sufficiently deep F164N imaging using F150W or F162M to estimate the continuum; however, the small JWST field of view samples only a limited volume at $z\sim5$, where massive quiescent galaxies are rare. A statistically meaningful MgII-selected sample at $z>3$ would therefore require a substantially wider-area near-infrared narrow-band survey.

\section{Conclusions}
\label{sec:conc}

Using DESI spectra of $\sim 2\times10^5$ galaxies at $0.4<z<0.8$, we have measured rest-UV absorption features along the optical D$_n$4000 sequence.
Our main conclusions are as follows:

\begin{enumerate}
    \item The DESI stacks define a statistical rest-UV counterpart to the optical $D_n(4000)$ sequence: MgII and MgI equivalent widths increase monotonically toward larger $D_n(4000)$, while H$\delta$ varies only slightly and lies below the single-burst model predictions. Strong MgII absorption is therefore a population-level signature of evolved stellar populations; for an individual galaxy it does not give a precise age. The UV-upturn should be taken into account, since otherwise it could be mistaken for star formation.
    \item The calibration motivates narrow- and medium-band searches for high-EW MgII absorbers at $z>1.5$, where the 4000\,\AA\ break is no longer covered by optical spectroscopy, to select evolved-galaxy candidates for spectroscopic follow-up.
\end{enumerate}

\begin{acknowledgements}
We thank the anonymous referee for the constructive and detailed suggestions that have significantly improved the quality of this work.
This work is supported by National SKA Program of China No. 2025SKA0150101. This work is sponsored by the Chinese Academy of Sciences (CAS), through grant Y329011V01 to the CAS South America Center for Astronomy (CASSACA). C.C. acknowledges NSFC grant No. 11803044 and 12173045. This work is supported by the China Manned Space Program with grant no. CMS-CSST-2025-A07. C.C., J.H., W.W. are supported by the CASSACA Key Research Project E52H540101 / E52H540201 / E52H540301 and the NAOC Research Program E5TG540101.

AI tools were used to suggest language improvements and to assist with refinement of the presentation of code used in the research process and reported in the manuscript. The GAI tool used was the web version of DeepSeek (https://chat.deepseek.com/). Responsibility for the final manuscript text lies entirely with the authors.

The DESI Legacy Imaging Surveys consist of three individual and complementary projects: the Dark Energy Camera Legacy Survey (DECaLS), the Beijing-Arizona Sky Survey (BASS), and the Mayall z-band Legacy Survey (MzLS). DECaLS, BASS and MzLS together include data obtained, respectively, at the Blanco telescope, Cerro Tololo Inter-American Observatory, NSF’s NOIRLab; the Bok telescope, Steward Observatory, University of Arizona; and the Mayall telescope, Kitt Peak National Observatory, NOIRLab. NOIRLab is operated by the Association of Universities for Research in Astronomy (AURA) under a cooperative agreement with the National Science Foundation. Pipeline processing and analyses of the data were supported by NOIRLab and the Lawrence Berkeley National Laboratory (LBNL). Legacy Surveys also uses data products from the Near-Earth Object Wide-field Infrared Survey Explorer (NEOWISE), a project of the Jet Propulsion Laboratory/California Institute of Technology, funded by the National Aeronautics and Space Administration. Legacy Surveys was supported by: the Director, Office of Science, Office of High Energy Physics of the U.S. Department of Energy; the National Energy Research Scientific Computing Center, a DOE Office of Science User Facility; the U.S. National Science Foundation, Division of Astronomical Sciences; the National Astronomical Observatories of China, the Chinese Academy of Sciences and the Chinese National Natural Science Foundation. LBNL is managed by the Regents of the University of California under contract to the U.S. Department of Energy. The complete acknowledgments can be found at https://www.legacysurvey.org/acknowledgment/.

The Siena Galaxy Atlas was made possible by funding support from the U.S. Department of Energy, Office of Science, Office of High Energy Physics under Award Number DE-SC0020086 and from the National Science Foundation under grant AST-1616414.

DESI construction and operations is managed by the Lawrence Berkeley National Laboratory. This research is supported by the U.S. Department of Energy, Office of Science, Office of High-Energy Physics, under Contract No. DE–AC02–05CH11231, and by the National Energy Research Scientific Computing Center, a DOE Office of Science User Facility under the same contract. Additional support for DESI is provided by the U.S. National Science Foundation, Division of Astronomical Sciences under Contract No. AST-0950945 to the NSF’s National Optical-Infrared Astronomy Research Laboratory; the Science and Technology Facilities Council of the United Kingdom; the Gordon and Betty Moore Foundation; the Heising-Simons Foundation; the French Alternative Energies and Atomic Energy Commission (CEA); the National Council of Science and Technology of Mexico (CONACYT); the Ministry of Science and Innovation of Spain, and by the DESI Member Institutions. The DESI collaboration is honored to be permitted to conduct astronomical research on Iolkam Du’ag (Kitt Peak), a mountain with particular significance to the Tohono O’odham Nation.

\end{acknowledgements}

\bibliographystyle{aa}
\bibliography{aa}

\begin{appendix}

\onecolumn

\section{UV continuum breaks: B(2640) and B(2900)}
\begin{figure}[ht!]
\centering
\includegraphics[width=0.85\textwidth]{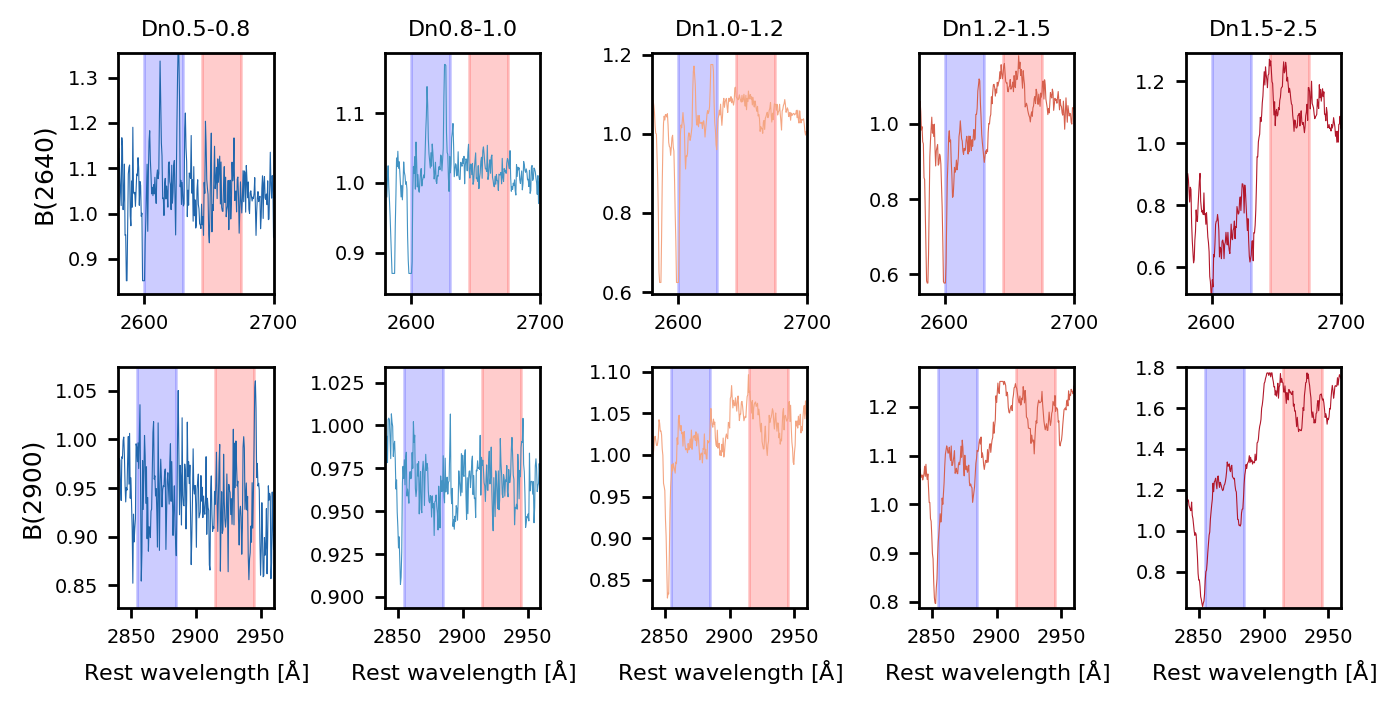}
\caption{Stacked DESI spectra ($z=0.4$--$0.6$) in the B(2640) and B(2900) break regions. Blue and red bands mark the continuum windows used for each break measurement. Both breaks strengthen systematically with increasing D$_n$4000.}
\label{fig:breaks}
\end{figure}

\begin{figure}[ht!]
\centering
\includegraphics[width=9cm]{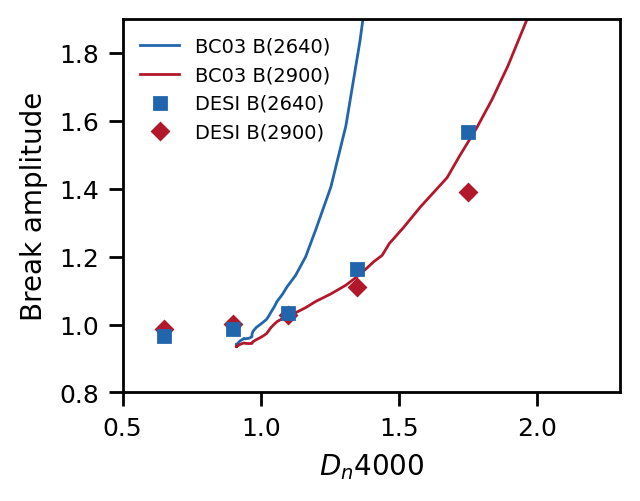}
\caption{B(2640) and B(2900) break amplitudes vs.\ D$_n$4000 for DESI stacked spectra ($z=0.4$--$0.6$). Blue and red solid lines show the BC03 SSP predictions for B(2640) and B(2900), respectively. Both breaks increase with stellar population age, with B(2640) showing a larger dynamic range.}
\label{fig:breaks_ew}
\end{figure}

We measure two rest-UV continuum breaks following the definitions of \citet{1997ApJ...484..581S}:
B(2640) $\equiv \bar{F}_\lambda(2645$--$2675\,\text{\AA})/\bar{F}_\lambda(2600$--$2630\,\text{\AA})$ and
B(2900) $\equiv \bar{F}_\lambda(2915$--$2945\,\text{\AA})/\bar{F}_\lambda(2855$--$2885\,\text{\AA})$.
Figure~\ref{fig:breaks} shows the stacked spectra in these two break regions for all five D$_n$4000 bins.
Both B(2640) and B(2900) increase from $\sim$0.97 at low D$_n$4000 to $\sim$1.6 and $\sim$1.4, respectively, at D$_n$4000$\sim$1.8, confirming that the overall UV continuum shape evolves coherently with the stellar population age.
The B(2640) break shows a larger dynamic range, making it a particularly sensitive age indicator in the rest-UV.
Figure~\ref{fig:breaks_ew} shows the measured break amplitudes as a function of D$_n$4000 alongside BC03 SSP predictions.

\twocolumn
\end{appendix}
\end{document}